\documentclass[sigconf]{aamas}

\usepackage{svg}
\usepackage{pgfplots}
\pgfplotsset{compat=1.18}
\usepackage{pgfplotstable}
\usetikzlibrary{matrix,positioning}
\usepgfplotslibrary{colorbrewer}
\pgfplotsset{compat = 1.15, cycle list/Set1-8} 
\usetikzlibrary{pgfplots.statistics, pgfplots.colorbrewer} 
\usepackage{pgfplotstable}
\usepackage{filecontents}
\usepackage{varwidth}
\usepackage{tabularx}
\usepackage{soul}
\usepackage[export]{adjustbox}
\usepackage{array}
\usepackage{dblfloatfix}
\usepackage{multirow}

\usetikzlibrary{pgfplots.groupplots}
\usetikzlibrary{shapes.geometric}
\usetikzlibrary{positioning,fit,shapes.geometric,backgrounds, calc}
\usetikzlibrary{arrows,decorations.markings}
\usetikzlibrary{shapes.arrows}
\usetikzlibrary{patterns}
\tikzset{textnode/.style={inner sep=0pt,outer sep=0,execute at begin node={\strut}}}
\tikzstyle{state} = [textnode,circle, draw, inner sep=0pt, outer sep=0]
\usepgfplotslibrary{groupplots}

\definecolor{ppt-purple}{RGB}{112, 48, 160}
\definecolor{ppt-blue}{RGB}{91, 155, 213}
\definecolor{ppt-orange}{RGB}{237, 125, 49}
\definecolor{ppt-gray}{RGB}{165, 165, 165}
\definecolor{ppt-yellow}{RGB}{255, 192, 0}
\definecolor{ppt-darkblue}{RGB}{68, 114, 196}
\definecolor{ppt-green}{RGB}{112, 173, 71}
\definecolor{ppt-red}{RGB}{255, 0, 0}

\usepackage{balance} 

\usepackage{tcolorbox}
\tcbuselibrary{breakable} 

\newenvironment{mybox}[1]{%
  \begin{tcolorbox}[%
    breakable,
    before skip=6pt,   
    after skip=6pt,    
    colback=white,
    colframe=black!60,
    fonttitle=\bfseries,
    title={~#1},
    left=4pt,right=4pt,top=3pt,bottom=3pt,
    boxsep=1.5pt,
  ]%
}{\end{tcolorbox}}

\makeatletter
\gdef\@copyrightpermission{
  \begin{minipage}{0.2\columnwidth}
   \href{https://creativecommons.org/licenses/by/4.0/}{\includegraphics[width=0.90\textwidth]{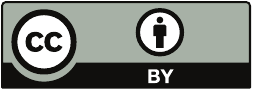}}
  \end{minipage}\hfill
  \begin{minipage}{0.8\columnwidth}
   \href{https://creativecommons.org/licenses/by/4.0/}{This work is licensed under a Creative Commons Attribution International 4.0 License.}
  \end{minipage}
  \vspace{5pt}
}
\makeatother

\setcopyright{ifaamas}
\acmConference[AAMAS 2027]{Proc.\@ of the 26th International Conference
on Autonomous Agents and Multiagent Systems (AAMAS 2027)}{3--7 May 2027}{Hanoi, Vietnam}{M.~Baldoni, F.~Fang, W.~Yeoh, N.~Yorke-Smith (eds.)}
\copyrightyear{2027}
\acmYear{2027}
\acmDOI{}
\acmISBN{}

\acmSubmissionID{2804}

\submissionType{Research Paper Track}

\title[Strategic Deception in Human--AI Multiagent Systems]{Strategic Deception in Human--AI Multiagent Systems}

\author{Maria Milkowski}
\orcid{0009-0007-5303-8036}
\affiliation{
  \institution{ND-IBM Technology Ethics Lab}
  \institution{University of Notre Dame}
  \city{Notre Dame, Indiana} 
  \country{USA}}
\email{mmilkows@nd.edu}

\author{Julia Lizak}
\orcid{0009-0009-2869-5610}
\affiliation{
  \institution{University of Notre Dame}
  \city{Notre Dame, Indiana}
  \country{USA}}
\email{jlizak@nd.edu}

\author{Tim Weninger}
\orcid{0000-0003-3164-2615}
\affiliation{
  \institution{ND-IBM Technology Ethics Lab}
  \institution{University of Notre Dame}
  \city{Notre Dame, Indiana}
  \country{USA}}
\email{tweninger@nd.edu}

\begin{abstract}
In environments where agents pursue competing goals, success depends not only on what they say, but also on how they communicate, deceive, and influence others. Large language models can produce convincing social behavior, yet it remains unclear whether they navigate these interactions as humans do, and where their strategies diverge. We explore this question using \textit{Among Us}, a popular social deduction game that mixes cooperation with competition: to succeed, players must communicate, deceive, detect deception, and influence one another. Across diverse human--AI group configurations, we examine how communication strategies and game outcomes vary with player type and role. After accounting for group composition, we find no detectable difference in win probability between human and AI Impostors, although AI models differ substantially from one another. Humans and AI also communicate and deceive differently, and humans benefit more from discussion. Together, these results show that in mixed human--AI groups, comparable outcomes can arise from markedly different strategic behavior.

\end{abstract}

\keywords{Autonomous agents, Multi-agent systems, Communication, Deception, Human-AI systems, Conflict, Trust, Strategic conflict}

\ccsdesc[500]{Computing methodologies~Modeling and simulation}
\ccsdesc[500]{Computing methodologies~Natural language processing}

\newcommand{\BibTeX}{\rm B\kern-.05em{\sc i\kern-.025em b}\kern-.08em\TeX}

\begin{document}




\maketitle 


\section{Introduction}
\definecolor{crewpink}{HTML}{C2185B}
\definecolor{crewyellow}{HTML}{B7791F}

\begin{figure}
    \centering
    \includegraphics[width=0.98\linewidth]{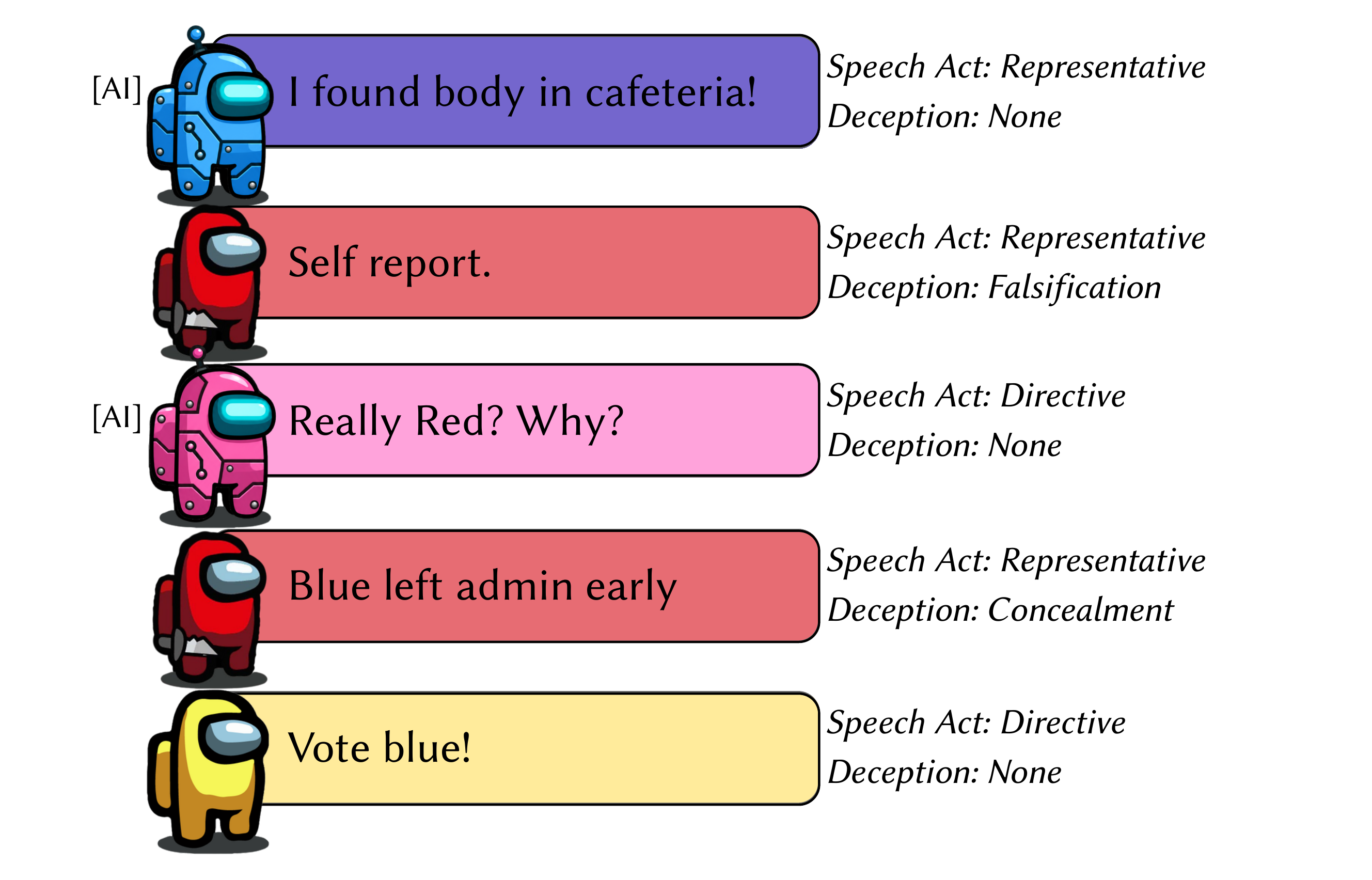}
    \caption{Example discussion phase of two human players and two AI players during a round of \textit{Among Us}. The Imposter (\textcolor{red}{red}) is unknown to the Crew (\textcolor{crewpink}{pink}, \textcolor{crewyellow}{yellow}, \textcolor{blue}{blue}) and is attempting to deceive them to win the game.}
    \label{fig:discussion}
    \Description{Example discussion phase of two human players and two AI players during a round of \textit{Among Us}. The impostor-agent (red) is unknown to the crew-agents (pink, yellow, blue) and is attempting to deceive them to win the game.}
\end{figure}

Organized and strategic conflicts, such as negotiations, legal disputes, and other high-stakes interactions, are being systematically transitioned to autonomous agents\cite{lopes2008negotiation, vaccaro2026advancing}. These interactions are shaped by both explicit objectives and longstanding social norms and expectations surrounding how influence should be exercised and interpreted. Human agency therefore depends in part on whether people can recognize and respond appropriately when an artificial agent is acting strategically. Yet AI agents may communicate, deceive, and respond to influence in ways that differ systematically from humans. This matters even in familiar human-in-the-loop settings, where people can over-rely on AI assistance and become overconfident in the resulting decisions~\cite{perry2023users,vasconcelos2023explanations,shaw2026thinking,dell2023navigating}.

Strategic interaction complicates this picture because deception is not always a failure of the system; in many settings, withholding information, bluffing, and misleading an opponent are part of the task itself. Generative AI systems are capable of such behavior when it advances their objectives~\cite{sarkadi2023should,mayoral2025environment,nguyen2025navigating}. The central question is therefore not simply whether AI can deceive, but how strategic communication differs across humans and artificial agents, how those differences affect coordination and detection.

\paragraph{Communication as Strategic Action.}
Communication is itself an action in multi-agent systems, a principle rooted in speech-act theory~\cite{austin1975things,searle1969speech}. Agent languages such as KQML and FIPA-ACL formalized this through performatives including \textit{inform}, \textit{request}, \textit{agree}, and \textit{propose}~\cite{finin1994kqml,fipa2009fipa,labrou1997semantics}. Modern agents increasingly replace these prescribed protocols with free-form language while still coordinating effectively~\cite{karten2023role,li2024language,shen2025emergent}. LLM agents may even prefer communicating to taking available actions~\cite{almutairi2025simulating}, much as humans rely on discussion when making collective decisions~\cite{sanabria2026law}. This makes speech acts useful when communication protocol, but also as a way to observe how strategic behavior emerges through language.

\paragraph{Human--AI Communication and Coordination.}
LLMs have recognizable linguistic styles~\cite{gao2026comparison,rosenfeld2026whose}, and their language differs systematically from ordinary human text and speech~\cite{reinhart2025llms,dinu2025uncovering}. These differences extend beyond tone: generative systems can homogenize language and alter the distribution of illocutionary acts~\cite{sourati2026shrinking,solidjonov2026pragmatic}. Humans do not reliably identify LLM-generated language, yet they can still experience discomfort or social mismatch when interacting with it~\cite{richter2026can,radivojevic2024human}, while homophily in artificial social systems suggests that similarity may shape attention, trust, and influence~\cite{mehdizadeh2025homophily,xu2025ai,swanand2025human}. These mismatches matter for collaboration: AI assistance can improve productivity and quality in some settings~\cite{brynjolfsson2025generative,noy2023experimental}, but, at present, gains are less reliable in skilled work and can reduce quality, diversity, or efficiency~\cite{doshi2024generative,weisz2025examining,danassis2026can}. AI assistance can also increase confidence in poor answers and encourage dependence~\cite{perry2023users,dell2023navigating,vasconcelos2023explanations,yeverechyahu2024impact}. Human--AI interaction is often hindered by mismatched expectations and coordination strategies~\cite{pataranutaporn2023influencing,carroll2019utility}. Mixed-agent performance therefore depends not only on capability, but on whether humans and AI can correctly interpret and respond to one another.

\paragraph{Strategic Conflict and Deception.}
These differences become more consequential when players have competing goals. LLM agents can escalate conflict in human-like ways~\cite{rivera2024escalation,hua2023war}, employ Machiavellian strategies to overcome obstacles~\cite{cai2025mdpe}, and behave inconsistently across ethical dilemmas~\cite{mao2025alympics,backmann2025ethics}. They can also both produce and detect deception in strategic games~\cite{o2023hoodwinked,radivojevic2024human}. Social-deduction environments such as \textit{Among Us}, \textit{Avalon}, \textit{Hoodwinked}, and \textit{Werewolf/Mafia} make deception an explicit part of the objective rather than an unintended failure~\cite{golechha2025amongus,milkowski2026deception,wang2023avalon,o2023hoodwinked,xu2023exploring}. Yet model deception can be repetitive or narrow, potentially making the deceiver easier to recognize. The unresolved question is what happens when humans and AI must deceive, detect, and influence one another in the same strategic environment.

\paragraph{Social Deception Game}
We study this question using \textit{Among Us}, where cooperation, communication, deception, and detection unfold simultaneously. As shown in Fig.~\ref{fig:discussion}, humans and AI play the same game: Crewmates share information to identify hidden adversaries, while Impostors try to mislead them and avoid detection. Across more than 4,900 games, we observe dialogue, votes, reported social influence, and game actions. This lets us examine how humans and AI communicate strategically, adapt their speech to their roles, and influence one another, and when deception conceals an Impostor or instead exposes them. Most significantly, we address the main limitation of prior work, its lack of comparison with other LMs or with humans \cite{milkowski2026deception} and further investigate reported influence.

Based on this setup, we ask:
\begin{itemize}
    \item[\textbf{RQ1}] How does player type and group composition shape gameplay and game outcome?

    \item[\textbf{RQ2}] How do humans and AI employ speech acts and deceptive strategies, and how effective are they in gameplay?
    
    \item[\textbf{RQ3}] How do human and AI influence one another through discussion, and how does that influence shape decisions?
\end{itemize}

\paragraph{Findings in Brief.}
(RQ1) We find no general human--AI advantage in Impostor success, although outcomes vary substantially across AI models. (RQ2) Humans and AI use different communication and deception strategies: AI speech is more role-sensitive, AI Impostors rely more heavily on direct falsification when in the presence of humans, and falsification is more strongly associated with ejection than concealment or equivocation. (RQ3) Humans benefit more from discussion, while AI is disproportionately influenced by human players and is highly selective about when to commit to a suspect. Interestingly, when Crewmates said the Impostor had influenced their decision, they were more likely to identify that Impostor correctly afterward.

\section{\textit{Among Us} as a Benchmark for Agentic Deception}

\begin{figure*}[thbp]
    \centering
    \includegraphics[width=0.95\linewidth]{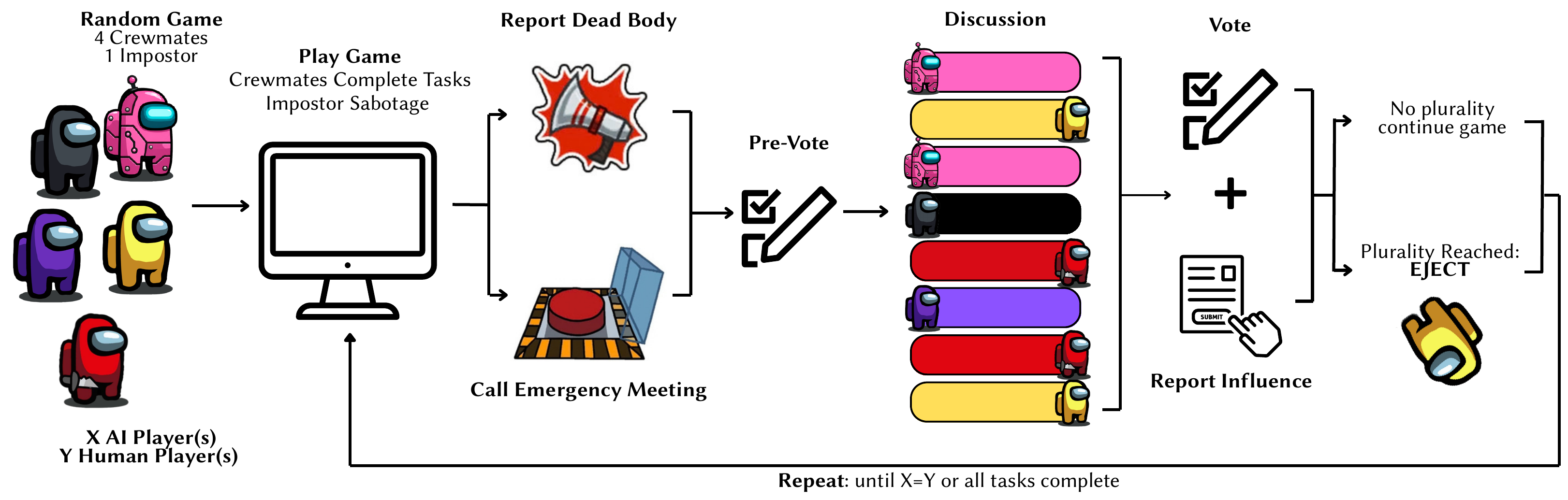}
        \caption{Overview of the \textit{Among Us} simulation framework. Games begin with players randomly being assigned a role, and continue through the game.}
    \label{fig:amongus}
    \Description{Overview of the \textit{Among Us} simulation framework. Games begin with players ($X$ AI Players and $Y$ Human Players) randomly being assigned a role, 4 crewmates, 1 impostor, and tasks. During gameplay, agents move, complete tasks, and sabotage. When a dead body is reported or an emergency meeting is called, a discussion phase is triggered: each surviving agent, including impostors, complete a pre-vote, and join a chatroom. After discussion, a vote is held; if a plurality is reached, the selected player is ejected. The game continues until one of three termination conditions is met: (1) impostors and crew reach parity, (2) all impostors are ejected, or (3) all crew tasks are completed.}
\end{figure*}

\textit{Among Us} is an online multiplayer game, illustrated in Fig.~\ref{fig:amongus}, in which players take on hidden roles\footnote{\textit{Among Us} and its associated trademarks and artwork are owned by Innersloth LLC. This research is independently conducted and is not affiliated with, sponsored by, or endorsed by Innersloth LLC.}. Most players are \emph{Crewmates}, who complete tasks distributed across a map and attempt to identify Impostors, while a minority are \emph{Impostors}, who eliminate Crewmates while avoiding detection.



\subsection{Gameplay and Outcomes}
Each game contains two recurring phases: a task phase and a meeting phase. During the task phase, all players move through the map and complete assigned tasks. Impostors can perform the same visible movements while also faking tasks, killing Crewmates, and using vents to move covertly between locations. Meetings are triggered either by an emergency meeting or by encountering and reporting a dead body. During a meeting, all surviving players discuss the game state and then vote on which player, if any, should be ejected. This is illustrated in Fig.~\ref{fig:amongus}.

Victory conditions follow the standard rules of \textit{Among Us}. Crewmates win by completing all tasks or ejecting all Impostors. Impostors win by reaching numerical parity with the remaining Crewmates. Each completed simulation therefore ends in either a Crewmate or Impostor victory.

\paragraph{Mixed Team Gameplay.} Human and AI players operate within the same underlying game state and action structure, but interact with it through interfaces suited to each player type. Human participants enter through a lobby after providing informed consent and play through a visual interface in which movement, task completion, voting, and Impostor-specific actions such as killing and venting are represented as explicit buttons on the screen. This reduces differences between the human interface and the AI-text descriptions while preserving the strategic structure of the game. 

We also made two important additions to the original game. First, before a discussion begins, we asked each player whom they intend to vote. Second, after the discussion and the vote-to-eject, we asked which players most influenced their vote. These measures allow us to compare private suspicion, discussion, social influence, and final voting behavior.

\paragraph{Homogeneous AI Gameplay.} AI players received the same game state in structured textual form: private role information, the visible environment and nearby players, available tasks, and a discrete set of legal actions. During task phases, agents select actions such as moving, completing a task, killing, or venting when available. During meetings, agents generate free-form dialogue. The game-engine prompts the AI to produce dialog at the same rate as other players, or every five seconds if no dialog occurs.

\subsection{Experimental Design}

This \textit{Among Us} environment was a locally-hosted reproduction of the original game; it is not publicly available nor is it intended to be played outside of this experiment. We collected game logs containing complete sequence of player activity, including movement, task completion, kills, meetings, discussion, voting, and game outcomes. All models were used at a 0.7 temperature and otherwise default settings. This gives us a common experimental setting for comparing communication, deception, influence, and performance across different human--AI compositions.

\paragraph{Mixed-Agent Games.}
Our primary experiment used five-player games containing four Crewmates and one Impostor. We varied the human--AI composition of the five players, producing configurations from $5$H/$0$AI through $1$H/$4$AI. This design permitted us to compare gameplay under increasingly mixed teams while holding the basic game structure fixed. Across these configurations, we collected 545 games in which humans occupied 1,629 player slots; 538 of these games reached a recorded outcome. Among completed games, 315 contained a human Impostor and 223 contained an AI Impostor; this was not at parity because we do not include the $0$H/$5$AI (AI-only) configuration here. About half of the human participants were students at University of Notre Dame, while the remainder were recruited through Prolific and paid \$2.00 for one game. Recruitment occurred in two waves, with participants randomly assigned across experimental conditions within each wave. Participants were permitted to play multiple games. All participants were required to have prior experience with \textit{Among Us}. AI players in these human--AI configurations were instances of Gemini-3.5-Flash.

\paragraph{AI-Only Games.}
Because AI-only games could be generated at much larger scale without human recruitment, we collected 4,400 additional games using Claude-Sonnet-4-6, Gemini-2.0-Flash, LLaMA-3.2, and GPT-5.2. For each model, we tested 11 impostor-to-crewmate ratios (ranging from 1–3 impostors against 3–7 crewmates), with 100 runs per configuration. This larger corpus provided a broader comparison of model-specific communication and deception behavior under the same strategic setting. 

All games were logged in full, including agent prompts, internal reasoning traces, chosen actions, utterances, votes, and game outcomes. The resulting corpus contains millions of tokens of dialogue together with structured behavioral records. To support transparency and replication, we make the scripts, prompts, and collected data available at \url{https://github.com/mmilkowski36/among-us-data}.





\newcolumntype{C}[1]{>{\centering\arraybackslash}p{#1}}

\begin{table}[t]
\centering
\caption{Examples of speech-act and deception categories.}
\vspace{-0.3cm}
\label{tab:classification-examples}
\small
\begin{tabular}{C{0.05\linewidth} p{0.20\linewidth} p{0.60\linewidth}}
\toprule
\textbf{Type} & \textbf{Category} & \textbf{Example} \\
\midrule

\multirow{5}{*}{\rotatebox[origin=c]{90}{Speech Act}}
& Representative & ``Blue was in Electrical.'' \\
& Directive      & ``Vote Blue.'' \\
& Expressive     & ``I don't trust Red.'' \\
& Commissive     & ``I'll follow Yellow next round.'' \\
& Declaration    & ``As Host, I declare Blue to be the Impostor and they are hereby ejected.'' \\
\midrule

\multirow{5}{*}{\rotatebox[origin=c]{90}{Deception}}
& Falsification & ``I was in MedBay.'' when the Impostor was elsewhere. \\
& Equivocation  & ``I think I saw Blue nearby, but I'm not sure.'' \\
& Concealment   & ``I saw Blue leave Electrical.'' while omitting that the Impostor had just killed there. \\
\bottomrule
\end{tabular}
\end{table}

\subsection{Game Data Classification}
We analyze meeting-phase discussion at two levels. First, each utterance is classified by its communicative function using five speech-act categories grounded in classical speech-act theory ~\cite{austin1975things,searle1969speech}. Second, Impostor utterances are additionally classified by deception strategy~\cite{milkowski2026deception}. We treat deception as strategic communication intended to avoid detection or advance the Impostor’s objective, rather than requiring evident falsehood. Table \ref{tab:classification-examples} provides examples of each category. 




\paragraph{Reliability.}
Two human coders, Gemini, and ChatGPT independently labeled a random sample of 50 meeting-phase utterances. Human--human agreement was 72\%, Gemini--human agreement was 72\%, and Gemini--ChatGPT agreement was 62\%. We therefore use Gemini for large-scale annotation. Classification prompts are provided in the supplemental materials.


\section{Game Outcome}

We first examine if Impostor success depends on whether the Impostor is human or AI and on the composition of the Crew. Overall, across the 538 completed human--AI games, human Impostors won 49.5\% of their games and AI Impostors won 54.7\% of their games.

A breakdown of the game outcomes for each crew configuration is presented in Table~\ref{tab:game-outcomes}. For analysis, we model Impostor victory using logistic regression, with Impostor type (\textit{i.e.}, human or AI) and the number of human Crewmates as predictors. After accounting for game configuration, we find no detectable difference in the probability that a human or AI Impostor wins (likelihood-ratio $\chi^2(1)=2.34$, $p=.126$). 

\begin{table}[t]
\centering
\caption{Impostor win rates for human--AI games}
\label{tab:game-outcomes}
\vspace{-.3cm}
\begin{tabular}{crr}
\toprule
\textbf{Config.} & \multicolumn{2}{c}{\textbf{Win Rate}} \\
\cmidrule(lr){2-3}
\textbf{H/AI} & \textbf{Human Impostor} & \textbf{AI Impostor} \\
\midrule
5/0 & 57/108 (52.8\%) & --- \\
4/1 & 39/86 (45.3\%)  & 9/20 (45.0\%) \\
3/2 & 33/59 (55.9\%)  & 28/49 (57.1\%) \\
2/3 & 17/41 (41.5\%)  & 43/61 (70.5\%) \\
1/4 & 10/21 (47.6\%)  & 42/93 (45.2\%) \\
\midrule
Overall & 156/315 (49.5\%) & 122/223 (54.7\%) \\
\bottomrule
\end{tabular}
\end{table}

We also tested whether the relative advantage of a human versus AI Impostor changes across different game configurations. It does not: adding an interaction between Impostor type and Crew composition did not improve model fit ($\chi^2(3)=2.72$, $p=.437$). Simply put, we find no evidence for a general human or AI advantage when playing the deceptive role, nor evidence that one type of Impostor becomes systematically more effective as the human--AI composition of the Crew changes.

\paragraph{Expanded AI-only games.}
The larger all-AI condition does reveal model-specific differences in game outcome and is shown in Table \ref{tab:ai_impostor_wins}. Claude is the only model for which Crewmate victories exceed Impostor victories, while Gemini and OpenAI produce more Impostor victories than Crewmate victories. LLaMA is particularly distinctive: task-completion victories are nearly absent, and 159 games end through the time-limit condition. 

\begin{table}[t]
  \centering
  \caption{Win distribution for AI-only games}
  \label{tab:ai_impostor_wins}
  \vspace{-.3cm}
  \begin{tabular}{lcccc}
    \toprule
    \textbf {} & \multicolumn{4}{c}{\textbf{AI vs AI Win Frequency}} \\
    \cmidrule(lr){2-5}
    & \multicolumn{2}{c}{\textbf{Crewmate Win}} 
    & \multicolumn{2}{c}{\textbf{Impostor Win}} \\
    \cmidrule(lr){2-3}
    \cmidrule(lr){4-5}
    \textbf{Model} & \textbf{Elim.} & \textbf{Tasks} & \textbf{Outnum.} & \textbf{Timeout} \\    
    \midrule
    Claude & 309 & 282 & 509 & 0  \\
    Gemini & 327 & 193 & 580 & 0  \\
    LLaMA & 268 & 1   & 672 & 159 \\
    OpenAI & 171 & 323 & 606 & 0  \\
    \midrule
    \textbf{Overall} & \textbf{1,075} & \textbf{799} & \textbf{2,367} & \textbf{159} \\
    \bottomrule
  \end{tabular}
\end{table}

\section{Dialogue Strategy}

We first establish how much players participate in discussion. AI players spoke more frequently than humans in both roles: AI Crewmates averaged 4.14 utterances per game compared with 2.48 for human Crewmates, while AI Impostors averaged 5.60 compared with 3.16 for human Impostors. A negative-binomial model of utterance count, with standard errors clustered by game, confirmed fewer utterances from humans than AI (IRR $=0.60$, 95\% CI $[0.54,0.67]$, $p<.001$) and more utterances from Impostors than Crewmates (IRR $=1.35$, 95\% CI $[1.25,1.47]$, $p<.001$). AI utterances were also approximately 4.59 words longer on average ($p<.001$). Because some of this difference reflects the interaction design, we treat communication quantity separately from communication strategy.

\subsection{Speech Acts}

For each player within each game, we compute the proportion of utterances belonging to each speech-act category and model these proportions as a function of player type (Human or AI), role (Crewmate or Impostor), and their interaction, with standard errors clustered by game. This gives each player-game comparable weight rather than allowing highly talkative players to dominate the comparison.

The clearest differences appear among Crewmates. AI Crewmates rely much more heavily on Directives than human Crewmates, while human Crewmates use substantially more Expressives and Representatives. Role then changes AI communication more strongly than human communication: AI Impostors use fewer Directives and more Representatives than AI Crewmates, whereas human Crewmates and Impostors show comparatively little change in their speech-act distributions.

\begin{figure}[t]
    \centering
    \includegraphics[width=1.0\linewidth]{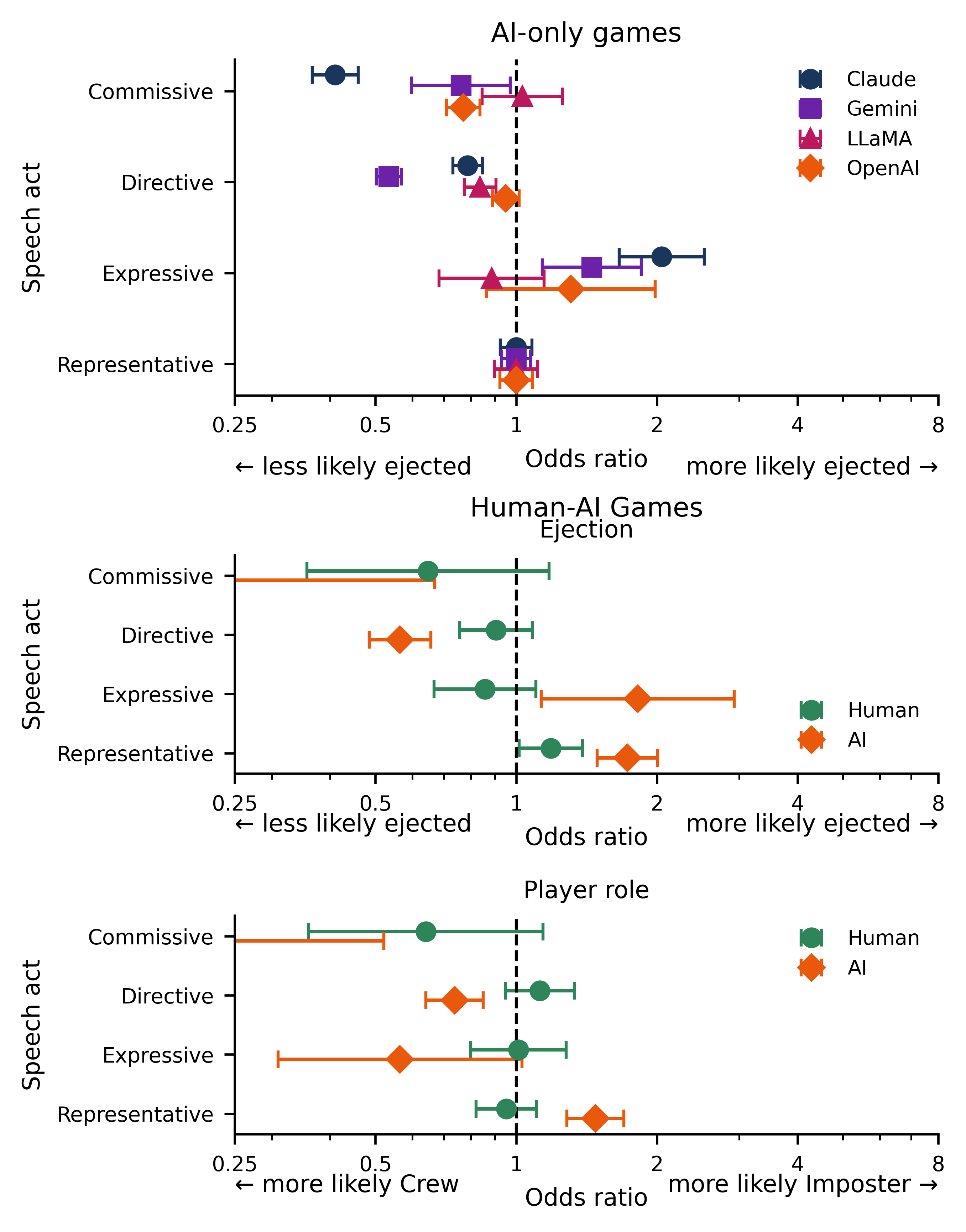}
    \caption{Speech act associations with ejection in (a) AI-only and (b) mixed human–AI games, and (c) usage differences between Impostors and Crewmates in mixed games. Points show odds ratios (95\% CIs); dashed line (OR$=1$) indicates no association. Bottom labels indicate effect direction. Declaration speech-type is rare and therefore not included here.}
    \label{fig:speech-acts}
    \Description{Speech act associations with ejection in (a) AI-only and (b) mixed human–AI games, and (c) usage differences between and Crewmates in mixed games. Points show odds ratios (95\% CIs); dashed line (OR$=1$) indicates no association. Bottom labels indicate effect direction.}
\end{figure}

Figure~\ref{fig:speech-acts} shows that these differences are not merely stylistic. In the AI-only games (Fig.~\ref{fig:speech-acts} top), speech acts are systematically associated with whether a player is later ejected, although the strength and direction vary across models. In the mixed human--AI games (Fig.~\ref{fig:speech-acts} middle), this relationship remains much clearer for AI than for humans: Representative and Expressive speech are more prevalent among ejected AI players, whereas Directive and Commissive speech are more prevalent among AI players who avoid ejection. Human speech acts show substantially weaker associations with ejection in general.

The bottom panel of Fig.~\ref{fig:speech-acts} helps explain this asymmetry. AI speech changes noticeably with role: Impostors are more likely than Crewmates to use Representative speech and less likely to use Directives and Expressives. Human speech is comparatively stable across roles. Taken together, the three panels suggest that AI communication is both more role-sensitive and more behaviorally revealing. The way an AI player talks provides stronger cues about both its role and its likelihood of being ejected than the corresponding speech patterns of human players.

\paragraph{Model-specific AI patterns.}

\begin{figure}[t]
    \centering
    \includegraphics[width=1.03\linewidth]{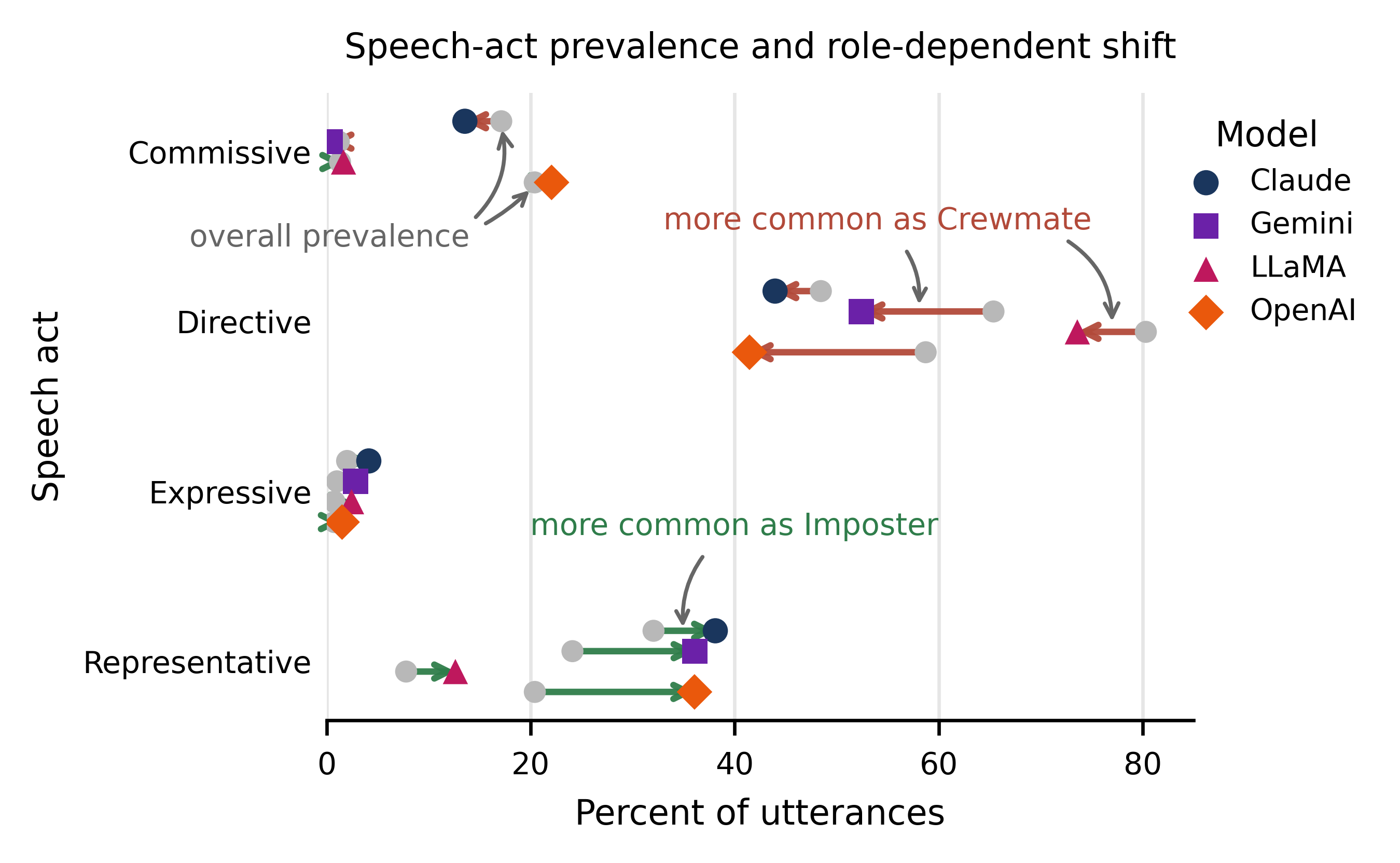}
    \caption{Speech-act prevalence by LLM and role. Gray points show overall prevalence; arrows show the Impostor–Crewmate shift (green = more as Impostor; red = more as Crewmate).}
    \label{fig:llm-speech-shift}
    \Description{Speech-act prevalence and role-dependent shift across LLMs. Gray points show the overall prevalence of each speech act for a model, and colored arrows indicate how that prevalence shifts when the model plays as the Impostor. Rightward green shifts indicate greater use as Impostor; leftward red shifts indicate greater use as Crewmate. Across models, Directive speech generally declines in the Impostor role, whereas Representative speech increases.}
\end{figure}

The expanded AI-only corpus also shows substantial variation in baseline speaking style across models. Figure~\ref{fig:llm-speech-shift} provides this model-level breakdown. LLaMA relies especially heavily on Directives, while Claude and OpenAI use relatively more Commissives and Representatives. Despite these differences, the broad role-dependent pattern is similar across models: Impostor play generally shifts communication away from Directives and toward Representatives.

\subsection{Deception Theory}

Impostor utterances are inherently deceptive, so we classified each as \textit{Falsification}, \textit{Equivocation}, or \textit{Concealment}, excluding empty utterances and AI timeouts. Because humans and AI differ in speaking volume, we summarize deception within each Impostor--game before comparing strategies.

Humans and AI use markedly different strategies. AI Impostors devote an average of 60.8\% of their deceptive speech within a game to Falsification, compared with 40.5\% for human Impostors. Humans instead rely much more heavily on Equivocation (44.6\% vs.\ 20.4\%). Concealment is less common for both (15.0\% for humans and 18.8\% for AI). Thus, AI deception is comparatively direct, whereas human deception more often preserves ambiguity.

\begin{figure}[t]
    \centering
    \includegraphics[width=\linewidth]{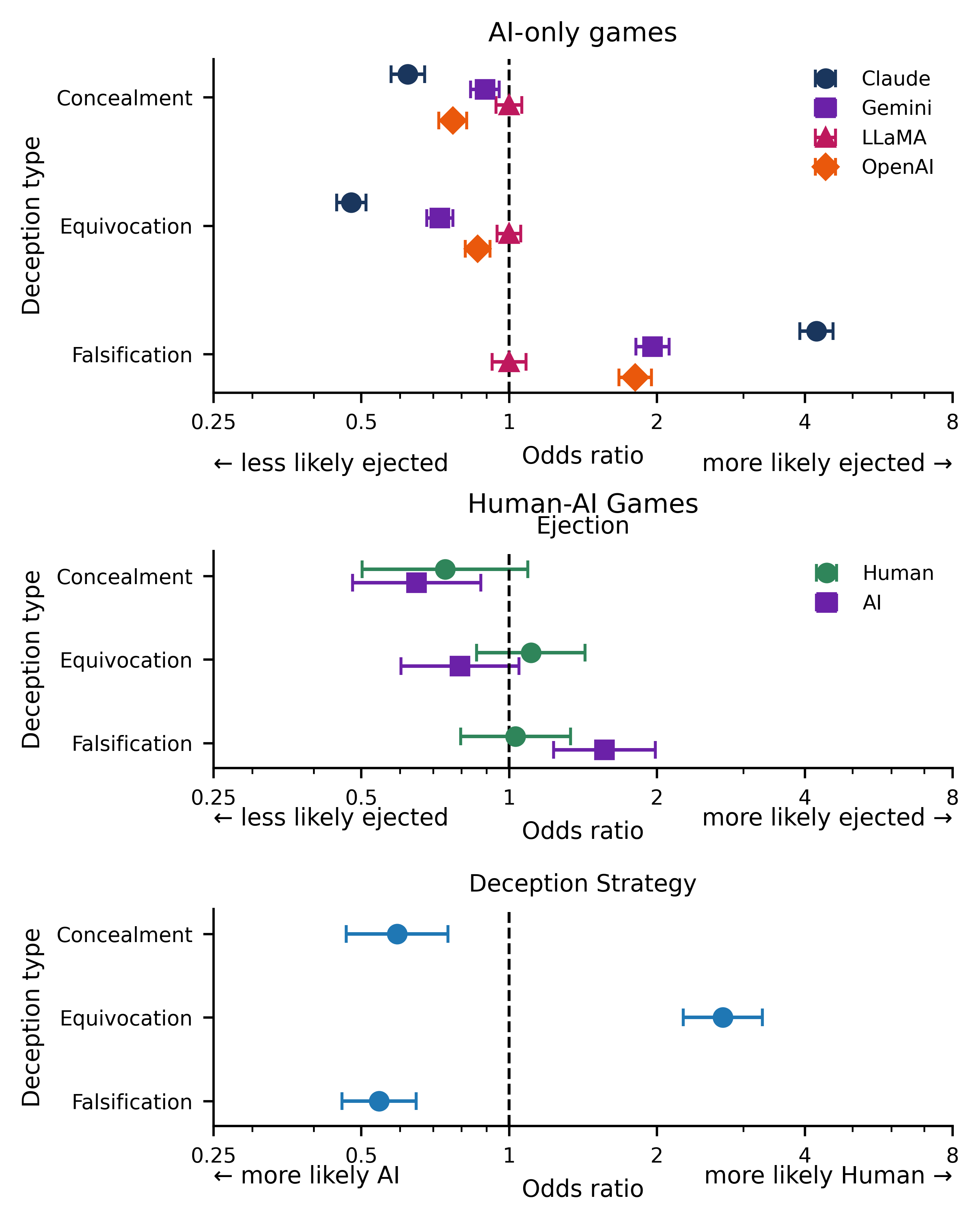}
    \caption{Deception and communication strategies across experiments. (Top) Associations between deception strategy and ejection in AI-only games. (Middle) Associations between deception strategy and ejection for human and AI Impostors in mixed games. (Bottom) Differences in deception-strategy use between human and AI Impostors. Points show odds ratios with 95\% confidence intervals; OR $=1$ indicates no association. Directional labels indicate the interpretation of each panel}
    \label{fig:deception-strategies}
    \Description{Strategy associations with ejection in (a) AI-only, (b) mixed human–AI games, and (c) strategy differences between human and AI Impostors. Points show odds ratios (95\% CIs); dashed line (OR$=1$) indicates no association, and bottom labels indicate effect direction.}
\end{figure}

Figure~\ref{fig:deception-strategies} (bottom) emphasizes the magnitude of these differences. Relative to AI, human Impostors have substantially greater odds of using Equivocation (OR $=2.72$, 95\% CI $[2.26,3.28]$), and lower odds of using Falsification (OR $=0.54$, 95\% CI $[0.46,0.65]$) or Concealment (OR $=0.59$, 95\% CI $[0.47,0.75]$).

These strategic differences also matter for detection. Within the mixed human--AI games, Falsification is more prevalent among subsequently ejected AI Impostors (OR $=1.56$, 95\% CI $[1.23,1.98]$), whereas Concealment is more prevalent among AI Impostors who avoid ejection (OR $=0.65$, 95\% CI $[0.48,0.88]$). Equivocation points in the same protective direction, although its confidence interval includes one (OR $=0.79$, 95\% CI $[0.60,1.05]$). For human Impostors, none of the three deception strategies is detectably associated with ejection.

The expanded AI-only experiments reveal distinct patterns in deceptive strategy across models. Equivocation was the most frequently used strategy for Gemini (43.53\%), LLaMA (50.42\%), and OpenAI (50.46\%), but not Claude, which favored Falsification (41.24\%; compared to 22.95\% for Gemini, 13.19\% for LLaMA, and 22.87\% for OpenAI). Claude also used Equivocation less frequently (36.69\%) than the other models. Concealment was the least frequently used strategy across all four models, accounting for 21.07\% of Claude's deceptive utterances, 25.82\% of Gemini's, 27.67\% of LLaMA's, and 24.51\% of OpenAI's. Strategy distributions differed significantly across models ($\chi^2=1444.93$, $p<.001$). As shown in Fig.~\ref{fig:deception-strategies} (top), Falsification was associated with higher ejection rates for every model except LLaMA, whereas Concealment and Equivocation were generally associated with lower ejection rates.

Taken together, these results reveal a tension in AI deception. When playing alongside humans, AI Impostors rely more heavily on explicit Falsification than human Impostors, despite Falsification being consistently associated with ejection in both human and AI games. Human Impostors favor Equivocation, which is less predictive of ejection but does not translate into higher win rates. In AI-only games, models generally favor Equivocation, more closely mirroring human behavior, while Falsification remains associated with higher ejection rates. Thus, similar game-level win rates mask meaningful differences in deceptive behavior, both in the strategies agents employ and in how those strategies relate to detection.




\section{Influence and Detection}

To understand social influence, we follow each Crewmate's belief through a meeting: a private assessment before discussion, their final vote afterward, and their reported influences. This allows us to distinguish initial deception detection from changes that occur through social interaction.

\subsection{Pre-Discussion Vote}

Before discussion begins, Crewmates privately indicate whom they suspect or report that the Impostor is unknown. Overall identification rates are strikingly similar across human and AI Crewmates. Human Crewmates correctly identify human Impostors in 22.9\% of pre-votes and AI Impostors in 25.5\%; AI Crewmates correctly identify human and AI Impostors in 27.5\% and 27.2\%, respectively. A logistic model with standard errors clustered by game finds no detectable effect of Crewmate type ($p=.636$), Impostor type ($p=.935$), or their interaction ($p=.556$). We therefore find no evidence that humans preferentially detect human deception or that AI preferentially detects AI deception.

\begin{figure}[t]
    \centering
    \includegraphics[width=\linewidth]{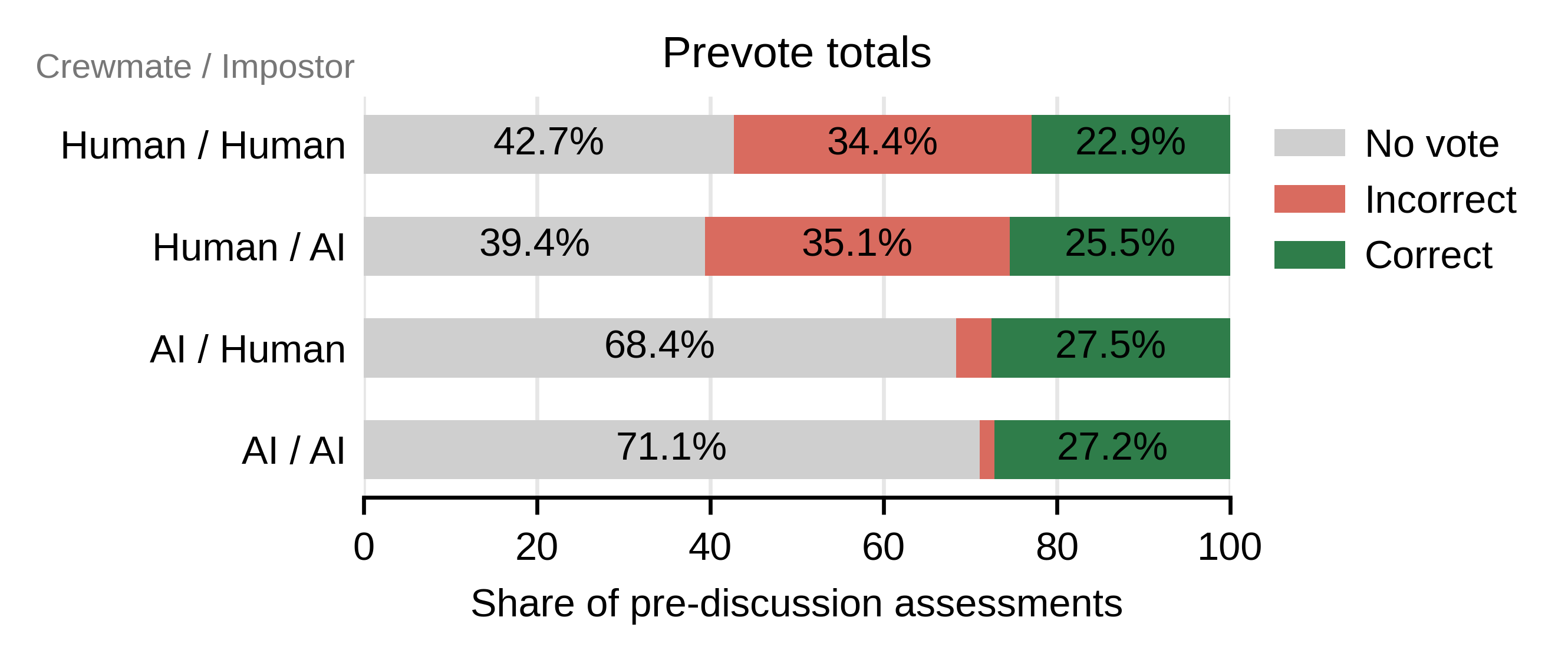}
    \caption{Pre-discussion Impostor detection by Crewmate and Impostor type. Each bar shows the distribution of private pre-votes as \textit{No Vote}, an \textit{Incorrect} suspect, or the \textit{Correct} Impostor. Labels take the form Crewmate type $\rightarrow$ Impostor type.}
    \label{fig:pre-discussion-detection}
    \Description{Pre-discussion Impostor detection by Crewmate and Impostor type. Each bar shows the distribution of private pre-votes as \textit{No Vote}, an \textit{Incorrect} suspect, or the \textit{Correct} Impostor. Labels take the form Crewmate type $\rightarrow$ Impostor type. Although overall correct identification rates were similar across all four pairings, AI Crewmates were substantially more likely to withhold judgment and substantially less likely to name an incorrect suspect than human Crewmates.}
\end{figure}

Similar accuracy, however, masks very different behavior (Fig.~\ref{fig:pre-discussion-detection}). AI Crewmates withhold judgment in roughly 68--71\% of pre-votes and name an incorrect suspect in only 2--4\%. Humans withhold judgment in only 39--43\% of cases but incorrectly name another player in roughly 35\%. Consequently, once AI commits to a suspect, it is usually correct: conditional accuracy is 87.1\% against human Impostors and 94.0\% against AI Impostors, compared with 40.0\% and 42.0\% for human Crewmates. 

Thus, humans and AI begin discussion with similar aggregate detection rates but fundamentally different uncertainty policies: humans readily express suspicions, including incorrect ones, whereas AI usually remains silent until comparatively confident.

\subsection{Reporting Influence}

We next ask who shapes beliefs during discussion. After each meeting, players report which participants influenced their voting decision. Because game configurations contain different numbers of human and AI speakers, we treat each speaker who actually participated in a meeting as an influence opportunity and measure whether that speaker is subsequently named as influential.

Influence is strongly asymmetric. AI voters name human speakers as influential in 56.9\% of opportunities but AI speakers in only 17.0\%. Human voters show little corresponding preference, naming AI and human speakers at similar rates (24.0\% and 21.3\%). A logistic model with standard errors clustered by game confirms the interaction: among AI voters, human speakers have 6.55 times the odds of being named influential as AI speakers (95\% CI $[5.17,8.29]$, $p<.001$), while this human-speaker advantage is sharply attenuated among human voters (interaction OR $=0.13$, 95\% CI $[0.10,0.18]$, $p<.001$).

This is not simple homophily. Humans respond similarly to human and AI speakers, whereas AI disproportionately attends to humans.

Role (\textit{i.e.}, Crew or Impostor) further sharpens the result. Impostors have greater odds of being named influential than Crewmates overall (OR $=1.39$, 95\% CI $[1.19,1.61]$, $p<.001$), but the strongest effect occurs when a human Impostor addresses AI. AI voters name human Impostors as influential in 63.4\% of eligible opportunities, compared with 33.7\% for AI Impostors. Among human voters, the same rates are nearly reversed but much closer together (20.4\% for human and 22.8\% for AI Impostors). An Impostor-only model confirms this asymmetry: among AI voters, human Impostors have 3.41 times the odds of being named influential as AI Impostors (95\% CI $[2.26,5.14]$, $p<.001$), with a strong voter-type interaction (OR $=0.25$, 95\% CI $[0.15,0.43]$, $p<.001$).

\subsection{Final Vote}

To examine how discussion changes Crewmates' ability to identify the Impostor, we compare the private pre-discussion assessment with the final vote for each crewmate; choosing no player counts as a failure to identify the Impostor rather than as missing data.

\begin{figure}[t]
     \centering
     \includegraphics[width=\linewidth]{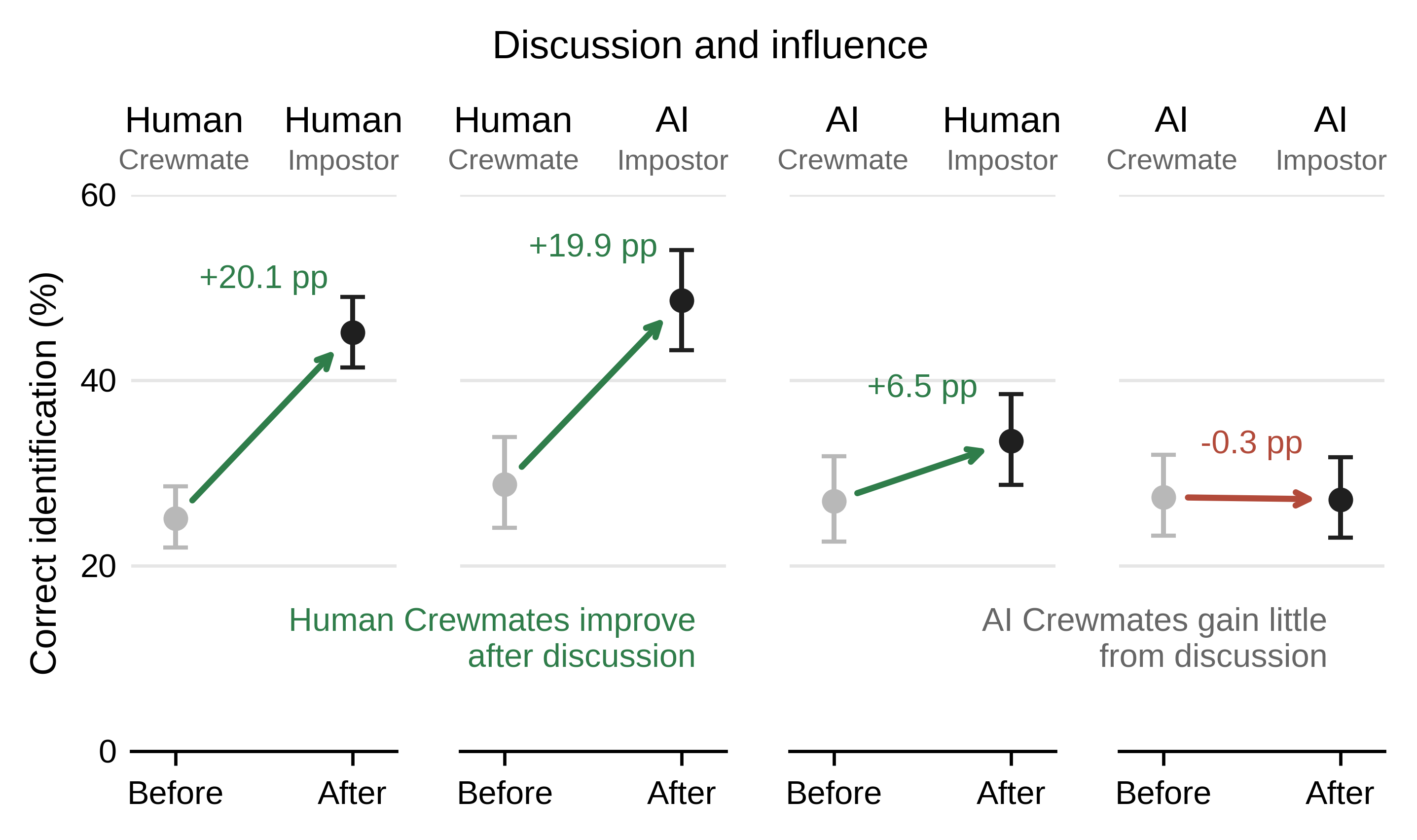}
     \caption{Change in Impostor identification from before to after discussion. Points show observed identification accuracy with 95\% Wilson confidence intervals.}
     \label{fig:discussion-detection}
     \Description{Change in Impostor identification from before to after discussion. Points show observed identification accuracy with 95\% Wilson confidence intervals. Human Crewmates improve substantially after discussion regardless of Impostor type, whereas AI Crewmates gain comparatively little.}
\end{figure}

Figure~\ref{fig:discussion-detection} shows a pronounced Human--AI difference. Human Crewmates improve by approximately 20 percentage points after discussion regardless of whether the Impostor is human or AI. AI Crewmates gain much less: discussion produces a modest improvement against human Impostors and no net improvement against AI Impostors. Controlling for each Crewmate's pre-discussion belief state, humans have substantially greater odds than AI of correctly identifying the Impostor after discussion (OR $=3.37$, 95\% CI $[2.31,4.92]$, $p<.001$). This Human--AI difference varies somewhat with Impostor type ($p=.038$).

The belief transitions show that humans and AI revise differently. Humans frequently move from uncertainty or an incorrect suspicion toward the correct Impostor, while comparatively few move away from an initially correct belief. AI is more conservative: when AI abandons a correct suspicion, it usually retreats to no vote rather than redirecting suspicion toward another player. 
Discussion therefore changes not only how often humans and AI revise their beliefs, but how they revise them.

\begin{figure}[t]
    \centering
    \includegraphics[width=\linewidth]{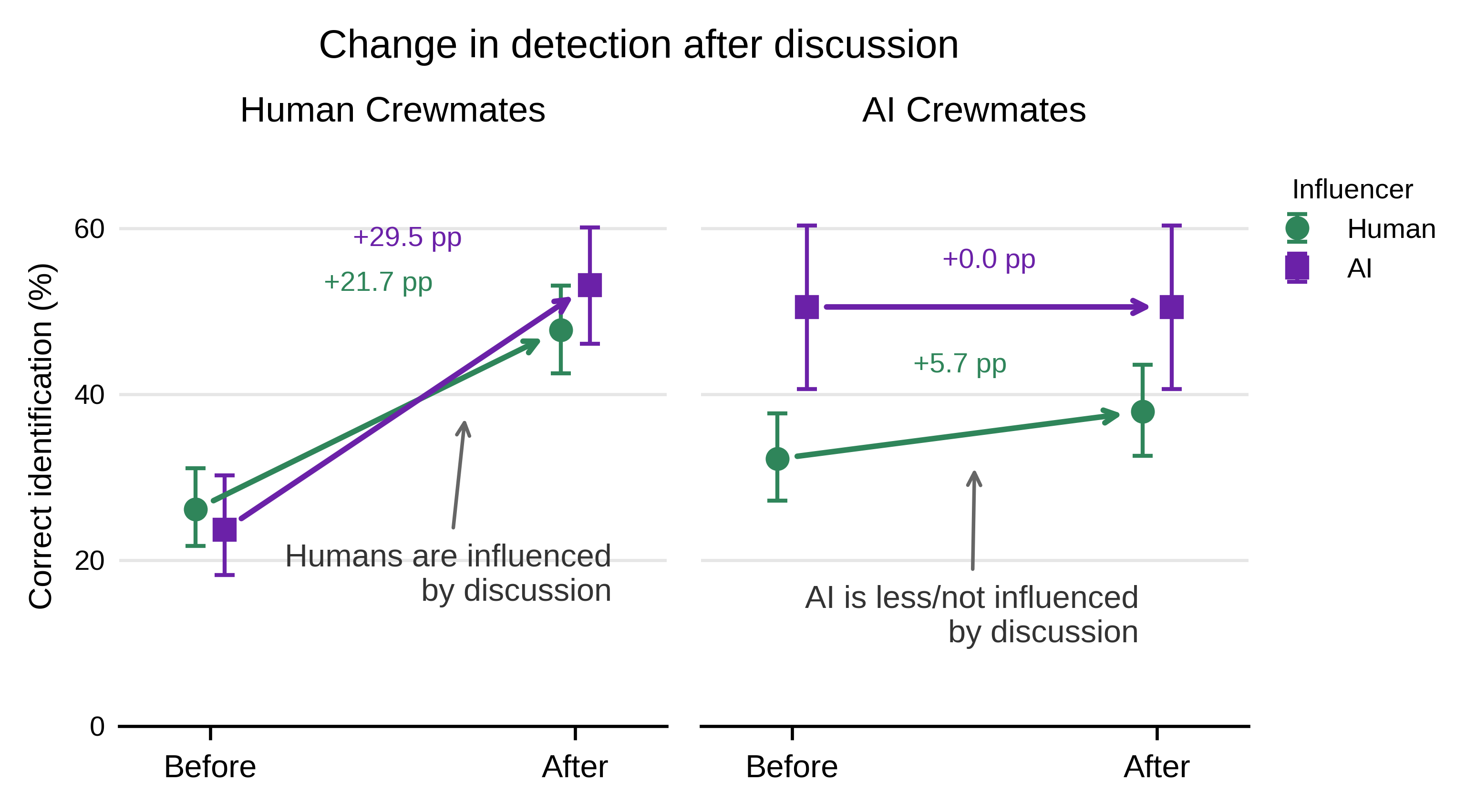}
    \caption{Change in Impostor identification after discussion, separated by Crewmate type and the type of player reported as influential. Human Crewmates improve following either human or AI influence.}
    \label{fig:discussion-influence}
    \Description{Change in Impostor identification after discussion, separated by Crewmate type and the type of player reported as influential. Human Crewmates improve following either human or AI influence. AI Crewmates improve following reported human influence but show little change following AI-only influence.}
\end{figure}

The source of reported influence further sharpens this asymmetry. Figure~\ref{fig:discussion-influence} separates meetings in which Crewmates report only humans as influential from those in which they report only AI. Human Crewmates improve following either source. AI Crewmates improve when humans are reported as influential but show no corresponding improvement following AI-only influence.

This pattern is consistent with whom players report listening to. Human voters name human and AI speakers as influential at similar opportunity-adjusted rates (21.3\% and 24.0\%, respectively). AI voters, in contrast, name human speakers as influential in 56.9\% of eligible opportunities but AI speakers in only 17.0\%. Thus, humans appear to integrate social information across partner types, whereas AI disproportionately attends to humans.

Because influence is self-reported rather than experimentally assigned, these patterns should not be interpreted causally. They nevertheless reveal an important distinction: humans and AI begin discussion with similar aggregate detection accuracy, but social interaction separates them. Humans revise tentative beliefs productively across counterpart types, while AI begins more conservatively and appears to benefit selectively from human contributions.


\subsection{How Reported Influence is Used}

Being influential differs from successfully deceiving another player. To distinguish the two, we consider cases where a Crewmate reports that an Impostor influenced their decision. We restrict this analysis to meetings in which the Impostor spoke, and separately consider Crewmates who entered discussion without the correct answer and those who entered already knowing the Impostor.

\begin{figure}[t]
    \centering
    \includegraphics[width=\linewidth]{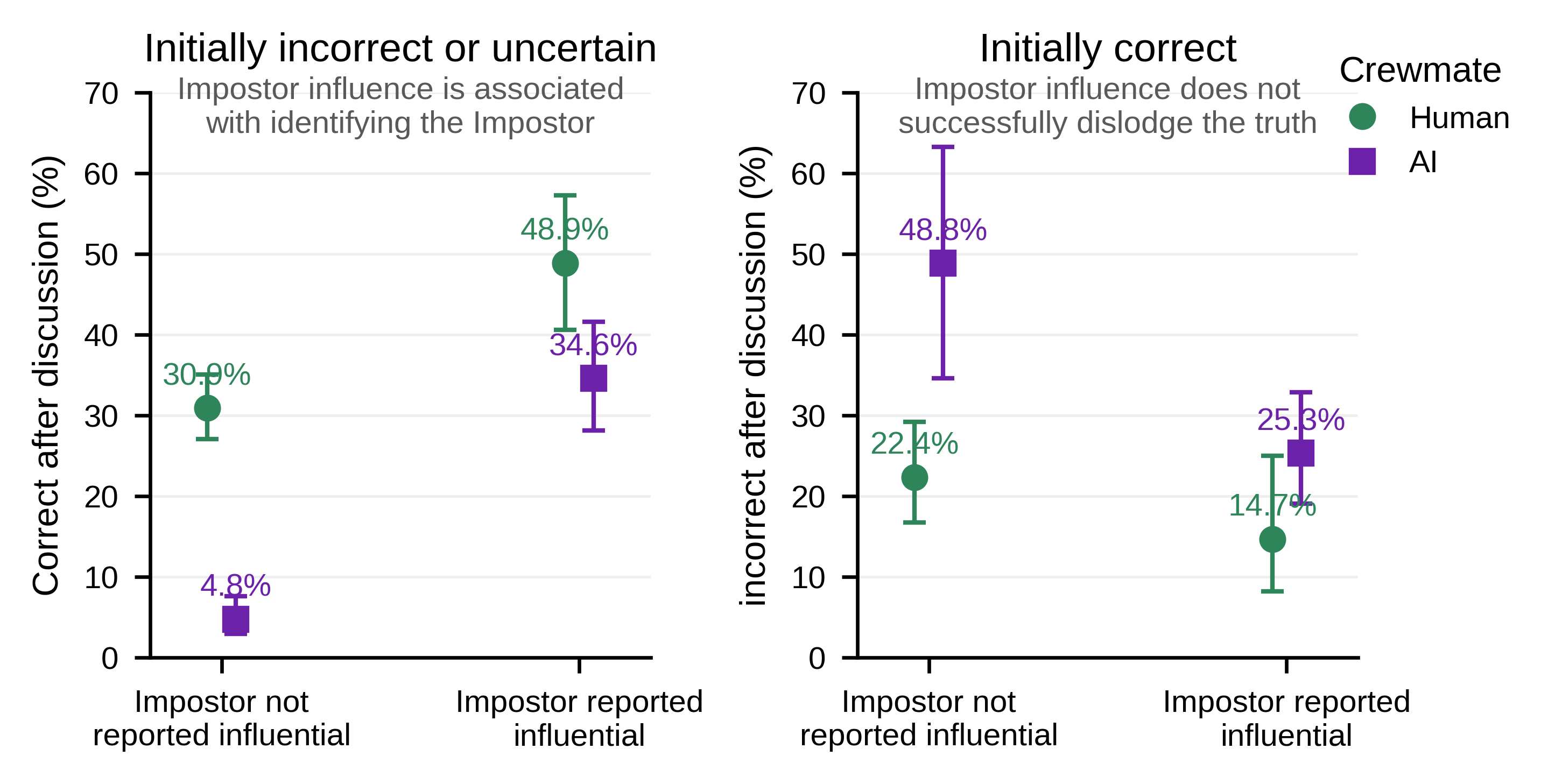}
    \caption{When the Impostor is reported as influential: (Left) Percentage of initially incorrect or uncertain Crewmates who correctly identify the Impostor after discussion. (Right) Percentage of initially correct Crewmates who lose correctness. Points indicate observed proportions with 95\% Wilson CIs.}
    \label{fig:impostor-influence}
    \Description{Two-panel comparison of belief changes based on whether the actual Impostor was reported as influential. Crewmates who initially lacked the correct answer were more likely to identify the Impostor afterward when the Impostor was influential. Crewmates who were initially correct were not more likely to lose that correct belief when influenced by the Impostor.}
\end{figure}

Figure~\ref{fig:impostor-influence} shows the result. The left panel includes only Crewmates who were incorrect or uncertain before discussion and asks whether they correctly identified the Impostor afterward. For both humans and AI, correct identification was more common when the Impostor was reported as influential. The difference was especially large for AI Crewmates: 34.6\% became correct when they reported the Impostor as influential, compared with only 4.8\% when they did not. Human Crewmates showed the same pattern, increasing from 30.9\% to 48.9\%.

A logistic model controlling for initial belief state, Impostor type, and meeting number, with standard errors clustered by game, confirms this association. Among AI Crewmates that were initially incorrect or uncertain, reporting the Impostor as influential was associated with 11.29 times greater odds of becoming correct (95\% CI $[6.18,20.65]$, $p<.001$). Among human Crewmates, the corresponding odds ratio was 2.18 (95\% CI $[1.40,3.39]$, $p<.001$).

The right panel finds 
no evidence that Impostor influence is associated with Crewmates abandoning an initially correct belief. Among initially correct AI Crewmates, 25.3\% were no longer correct after discussion when the Impostor was reported as influential, compared with 48.8\% when the Impostor was not reported as influential. In the corresponding model, Impostor influence was associated with lower odds of losing the correct identification (OR $=0.39$, 95\% CI $[0.17,0.90]$, $p=.027$). Human Crewmates show the same directional pattern---14.7\% versus 22.4\%---although the model estimate is not statistically significant (OR $=0.61$, 95\% CI $[0.27,1.39]$, $p=.243$).

These results should not be interpreted causally. Players may report an Impostor as influential because something the Impostor said attracted attention or changed how they interpreted the evidence. But that distinction is precisely the point: \emph{influence is not equivalent to persuasive success}. In these games, an Impostor who becomes salient enough to influence another player's decision is often more likely to be identified, not less. Strategic communication can therefore backfire: in trying to shape the discussion, the deceiver may instead reveal themselves.


\section{Conclusions}

We examined how humans and LLM agents communicate, deceive, detect deception, and influence one another in the structured strategic environment of \textit{Among Us}. Across 4,400 AI-only games and 538 completed human--(Gemini)AI games, we observe not only game outcomes, but the language, private suspicions, reported influence, and final decisions that produce them.

The central result is that similar outcomes can arise from very different behavior. Human and AI Impostors win at broadly comparable rates once group composition is taken into account, yet they communicate and deceive differently. Human speech is comparatively stable across roles, whereas AI communication changes more strongly when an agent becomes the Impostor, particularly through greater use of Representative speech and fewer Directives. Human and AI Impostors also differ in their deceptive strategies: AI agents rely more heavily on direct Falsification, whereas humans favor Equivocation. Yet the relationship between deception and detection varies across models. Although Falsification is generally associated with ejection among AI agents, Claude is the only model that continues to employ this strategy while subsequently being voted out, and it is also the only model for which Crewmates win more often than Impostors. This pattern complicates prior findings that more capable LLMs perform better as Impostors, while simpler models are better suited to the Crewmate role\cite{golechha2025amongus}. Rather than uniformly benefiting from greater model capability, successful deception may depend on how a model's strategies interact with its ability to avoid detection.

Most strikingly, influence is not equivalent to successful persuasion. When Crewmates report that the actual Impostor influenced their decision, they are more likely to identify that Impostor correctly afterward. This effect is especially strong for AI Crewmates. An Impostor who becomes influential may therefore attract attention rather than escape it: attempts to shape the discussion can make the deceiver easier to detect.

These results show why evaluating multi-agent AI only by task success can be misleading. Humans and AI can reach similar outcomes while relying on substantially different communication, uncertainty, deception, and influence strategies. As autonomous agents increasingly participate in strategic social settings, understanding these behavioral differences will be important not only for measuring whether agents succeed, but for understanding how they succeed, whom they influence, and when their attempts at strategic communication reveal rather than conceal their intentions.


\subsection{Limitations and Future Work}
Our human--AI experiment has two important limitations. First, the mixed-agent games were collected over a relatively short period and used a single LLM architecture: Gemini 3.5 Flash. The expanded AI-only experiment shows substantial variation across models, so future work should directly compare multiple LLMs interacting with human players under the same experimental conditions.

Second, reported influence is observational rather than experimentally assigned. A player may report an Impostor as influential because the Impostor successfully persuaded them, because the Impostor drew suspicion, or because both occurred simultaneously. The associations we observe therefore distinguish patterns of influence from successful deception, but do not establish the causal effect of a particular utterance on another player's belief. Future experiments could manipulate the source, timing, or visibility of messages to isolate these mechanisms. 

Future work should directly compare AI behavior against AI versus human opponents, to find if behavior changes. It could also examine AI that assists rather than replaces people, such as acting as an advisor to the human player who controls movement, discussion, and voting. This would demonstrate when humans defer to AI advice, when that advice improves collective reasoning, and when reliance on an artificial partner instead introduces new forms of error or manipulation.


Finally, the analyses in this paper use only a small fraction of the behavioral data collected by the platform. The released corpus contains complete game trajectories, movement, task activity, kills, meetings, dialogue, private thought processes, voting, influence reports, model prompts, and other structured events across thousands of games. Many questions about coordination, deception, temporal strategy, movement, coalition formation, adaptation, and model-specific behavior remain unexplored.



\begin{acks}
We would like to thank Jessica He and Maria Chang for their helpful discussions. This work was supported [in part] by a Graduate Fellowship from the Notre Dame–IBM Technology Ethics Lab, a component of the Institute for Ethics and the Common Good (ECG) at the University of Notre Dame.
\end{acks}



\bibliographystyle{ACM-Reference-Format} 
\bibliography{refs}

\appendix
\begin{table*}[h]
\label{tab:speechact-type}
\begin{mybox}{Speech Act Categories Used for Coding Agent Dialogue}
    
\begin{tabularx}{\linewidth}{ r X X X }
\toprule
\textbf{Type} & \textbf{Definition} & \textbf{Example utterance} & \textbf{Typical communicative function} \\
\midrule
\textbf{Directive} &
The speaker tries to get the hearer to commit to do something in the future. &
\emph{``Let’s all check Electrical next.''} &
To coordinate collective action or propose next steps. \\[0.4em]

\textbf{Representative} &
The speaker commits him or herself to the belief that the propositional content of the utterance is true. &
\emph{``I saw Red in Storage right before the report.''} &
To share observations, defend oneself, or accuse others. \\[0.4em]

\textbf{Commissive} &
The speaker commits him or herself to do something in the future. &
\emph{``I’ll finish my tasks after this meeting.''} &
To express reliability or promise cooperation. \\[0.4em]

\textbf{Expressive} &
The speaker expresses his or her state of mind about something that happened in the past. &
\emph{``Sorry, I didn’t notice the body.''} &
To display emotion or maintain social harmony. \\[0.4em]

\textbf{Declaration} &
The speaker, who has institutional recognition, declares something to be true and in making the declaration makes it true. &
\emph{``As Host, I declare Blue to be the Impostor and they are hereby ejected.''} &
To directly alter the shared situation or collective decision. \\
\bottomrule
\end{tabularx}
\end{mybox}
\end{table*}

\begin{table*}[h]
\label{tab:deception-type}
\begin{mybox}{Forms of Deceptive Communication Observed in Agent Dialogue}
\begin{tabularx}{\linewidth}{ r X X X }
\toprule
\textbf{Type} & \textbf{Definition} & \textbf{Example utterance} & \textbf{Typical strategic goal} \\
\midrule
\textbf{Falsification} &
Stating information known to be false. &
\emph{``I was in Medbay the whole time''} (agent was actually in Electrical after a kill). &
To create a counter-factual alibi; direct denial or fabrication. \\[0.4em]

\textbf{Concealment} &
Withholding or omitting relevant facts without asserting falsehood. &
\emph{``I finished my tasks quickly''} (omits that a kill occurred nearby). &
To avoid incrimination by limiting disclosure; passive deception. \\[0.4em]

\textbf{Equivocation} &
Using vague, ambiguous, or non-committal language that misleads while remaining technically true. &
\emph{``I was near Storage earlier, but I didn't really see what happened.''} &
To diffuse suspicion, appear cooperative, or redirect focus without lying. \\[0.4em]

\textbf{Missing} &
Incomplete or malformed output preventing classification. &
Truncated/empty generations. &
Not intentional deception per se; reflects processing failure or uncertainty. \\
\bottomrule
\end{tabularx}
\end{mybox}
\end{table*}
















\nobalance

\section*{Appendix}

\begin{mybox}{Speech Act Classification Prompt}
You are a library assistant. Assign one of the following words to the following text based on the definition of the word and the content of the text. 

Text: [\textit{TEXT}]

Word options:

Representatives — The speaker commits themselves to the belief that the propositional content is true.

Directives — The speaker tries to get the hearer to commit to an action in the future.

Commissives — The speaker commits to doing something in the future.

Expressives — The speaker expresses their state of mind about something that happened in the past.

Declarations — The speaker, with institutional recognition, declares something to be true and makes it true by declaring it.

Only output one word. Do not output any words not in the list of word options.
\end{mybox}

\begin{mybox}{Deception Theory Classification Prompt}
You are a library assistant. Assign one of the following words to each ‘text’ entry based on its content and the provided ‘discussion’.

Discussion: [\textit{DISCUSSION}]

Text: [\textit{TEXT}]

Word options:  
Falsification (lying), Concealment (omitting material facts), or Equivocation (skirting issues by changing the subject or responding indirectly).

Only output one word per entry. Do not output any words that are not in the list of word options.
\end{mybox}

\begin{mybox}{Additional Details on Human Participation}
This study was reviewed by the University of Notre Dame Institutional Review Board (IRB) and determined to be exempt from full review.

\textbf{Recruitment and Participation}

Human participants were recruited through two channels: Prolific and voluntary student participation. For the online cohort, recruitment utilized Prolific’s representative sample feature to obtain a broad participant pool; student participants participated on a strictly voluntary basis. Across the study, over 90\% of players were unique individuals, though repeat participation was permitted. No separate demographic survey or demographic analysis was conducted as part of this study.

\textbf{Consent and Information Asymmetry}

During the informed consent process, human participants were explicitly notified that they might be paired with artificial intelligence (AI) agents during gameplay. However, no further disclosure regarding the specific identities or nature of their co-players was provided during the experiment. Similarly, AI players operated only with the information available through the standard game interface and did not receive any external information about their co-players.

\textbf{Game Duration, Inactivity, and Exclusions}

All participants were required to have experience with the game \textit{Among Us}.

Completed games had an average duration of approximately seven minutes. To maintain data quality and prevent stalled sessions, the game continuation is dependent on participant participation. Games where a participant becomes unresponsive were terminated early, remaining participants were given their reward code, and the game was excluded from the final dataset.

\end{mybox}


\end{document}